\documentclass[9pt,twocolumn,twoside]{opticajnl}
\journal{opticajournal} 

\setboolean{shortarticle}{true}

\usepackage{lineno}
\usepackage{textcomp}

\title{Cryogenic Operation of a Micro-Transfer Printed Lithium Niobate Modulator}

\author[1,2,*]{Nina Zdravković\textsuperscript{\textdagger}}
\author[1,2]{Jasper De Witte\textsuperscript{\textdagger}}
\author[1,3]{Anja Ulrich}
\author[1,2]{Margot Niels}
\author[4]{Kevin Boon}
\author[5]{Isaac Luntadila Lufungula}
\author[1,3]{Danut-Valentin Dinu}
\author[1,2]{Ewoud Vissers}
\author[1,2]{Patrick Nenezic}
\author[3]{Sofie Janssen}
\author[3]{Sadhishkumar Balakrishnan}
\author[3]{Suseendran Jayachandran}
\author[1,2]{Gunther Roelkens}
\author[1,2]{Maximilien Billet}
\author[1,2]{Dries Van Thourhout}
\author[1,2]{Bart Kuyken}
\author[1,3]{Christian Haffner}
\author[1,2]{Kasper Van Gasse}

\affil[1]{Photonics Research Group, Ghent University-imec, Ghent, Belgium}
\affil[2]{Center for Nano- and Biophotonics (NB-Photonics), Ghent University, Ghent, Belgium}
\affil[3]{imec, Leuven, Belgium}
\affil[4]{Graduate School of Quantum Science and Technology, Korea Advanced Institute of Science and Technology, Daejeon, Republic of Korea}
\affil[5]{Photonic Integration Group, Eindhoven University of Technology, Eindhoven, The Netherlands}
\affil[*]{nina.zdravkovic@ugent.be, \textsuperscript{\textdagger}These authors contributed equally to this work.}

\begin{abstract}
Cryogenic electro-optic modulators are essential building blocks for quantum photonic integrated circuits. Here, we investigate the cryogenic performance of a micro-transfer printed lithium niobate ($\mathrm{LiNbO_3}$) modulator by tracking its electro-optic response from room temperature to 4~K and subsequent temperature cycling. The device maintains robust operation throughout the measurement, with the single-arm drive half-wave voltage increasing from 6.6~V at room temperature to 7.7~V at 4~K, consistent with the known reduction of the $\mathrm{LiNbO_3}$ Pockels coefficient at cryogenic temperatures. Repeated thermal cycling produces no performance degradation, demonstrating the reliability of transfer printed $\mathrm{LiNbO_3}$ for cryogenic electro-optic and quantum transduction applications.
\end{abstract}

\setboolean{displaycopyright}{false} 

\begin{document}

\maketitle

\section{Introduction}
Cryogenic photonic integrated circuits (PICs) are attracting increasing interest for quantum technologies, including quantum networking, microwave-to-optical transduction, and quantum computing. Many of these applications require electro-optic (EO) functionality that can operate reliably at cryogenic temperatures with low optical loss. While significant effort has recently been devoted to developing EO materials with enhanced cryogenic performance, including thin-film strontium titanate (STO) \cite{ulrichEngineeringHighPockels2025} and barium titanate (BTO) \cite{eltes2020integrated}, thin-film lithium niobate (TFLN) remains one of the most mature integrated EO platforms due to its low optical loss despite it's lower EO response \cite{kuttnerCryogenicNonlinearProcesses2026,hanThermoopticCharacterizationThinfilm2025,herzogElectroopticBehaviorLithium2008a,zhuIntegratedPhotonicsThinfilm2021,shams-ansariReducedMaterialLoss2022}.

TFLN devices have already been employed in cryogenic quantum systems, including microwave-to-optical transducers \cite{youssefiCryogenicElectroopticInterconnect2021,holzgrafeCavityElectroopticsThinfilm2020,shenPhotonicLinkSinglefluxquantum2024,mckennaCryogenicMicrowavetoopticalConversion2020} and modulators \cite{changLithiumNiobateModulator2025}. However, these demonstrations have relied on monolithically fabricated TFLN platforms. While such platforms offer excellent EO performance, integration of lithium niobate into high-volume CMOS photonic manufacturing remains challenging due to contamination concerns \cite{wandeslebenInfluencesDiffusionEffects2024}. Furthermore, heterogeneous integration with other photonic and electronic building blocks is more naturally achieved on silicon photonic platforms.

Micro-transfer printing ($\mu$TP) has recently emerged as a promising approach for heterogeneous integration of TFLN with silicon photonics \cite{nielsAdvancesMicroTransferPrinting2026,wuHeterogeneousBackEndofLineIntegration2026, yuAdvancementsTransferPrinting2025, chenMicroTransferPrintingSilicon2026}. By combining the electro-optic performance of TFLN with the scalability and ecosystem of silicon photonics, $\mu$TP offers a potential route toward more complex cryogenic quantum-photonic systems. Although $\mu$TP TFLN devices have demonstrated excellent room-temperature performance \cite{nielsCentimetrescaleMicrotransferPrinting2025,nielsDemonstrationLithiumNiobate2025}, their cryogenic behavior and resilience to repeated thermal cycling have not yet been investigated. Here, we characterize a $\mu$TP TFLN modulator from room temperature down to 4~K and evaluate its stability under repeated thermal cycling. We observe the expected cryogenic reduction in EO efficiency while maintaining robust device operation, and find no measurable degradation after seven thermal cycles.

\section{Device and Cryogenic Measurement Setup}

\begin{figure*}[t]
\centering
\includegraphics[width=0.8\linewidth]{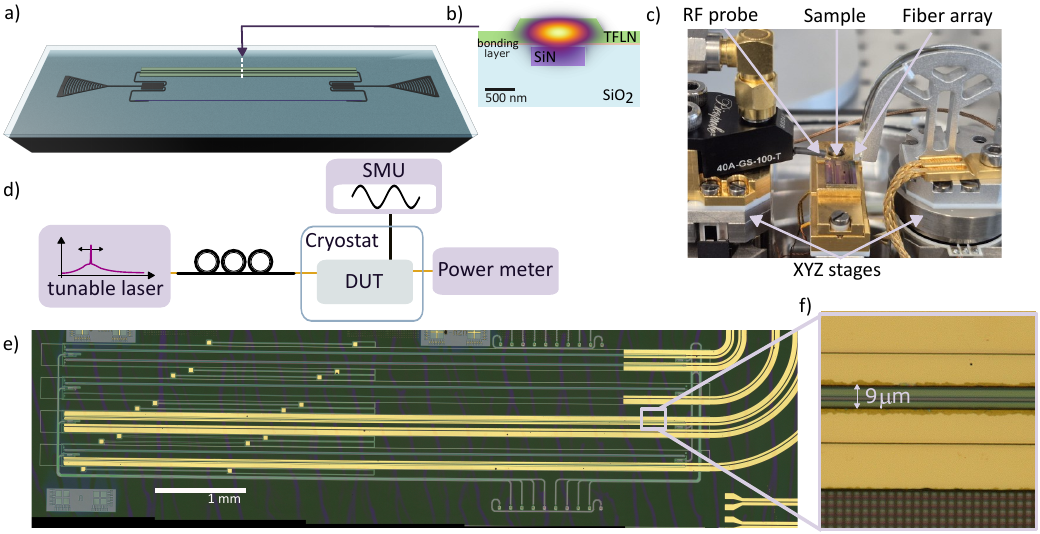}
\caption{$\mu$TP TFLN modulator and cryogenic measurement setup. (a) Schematic of the hybrid Si/SiN/TFLN Mach-Zehnder interferometer with a $\mu$TP TFLN phase shifter integrated in one arm. (b) Cross-section of the modulation region showing the simulated optical mode profile. (c) Photograph of the device mounted for cryogenic measurements, showing the RF probe, fiber array, and XYZ positioning stages. (d) Schematic of the cryogenic electro-optic characterization setup. (e) Microscope image of the fabricated modulator. (f) Zoom-in of the $\mu$TP TFLN phase shifter.}
\label{fig:device_setup}
\end{figure*}

Cryogenic measurements were performed on a Mach-Zehnder interferometer on a hybrid Si/SiN platform, with a $\mu$TP TFLN coupon integrated in one arm to form the active phase shifter (Fig.~\ref{fig:device_setup}(a)). The silicon layer is used to implement passive waveguides, grating couplers and MMIs, while the SiN is used to implement a hybrid SiN/TFLN waveguide in the phase shifting section of the MZI.
The detailed device design and fabrication process are described in Ref.~\cite{zhengMicroTransferPrintingLithium2026}. 
Light is routed from the Si layer and coupled to the hybrid SiN/TFLN modulation section through a bilayer Si/SiN transition.
The effective length of the hybrid SiN/TFLN modulation section is 6.6~mm.

Figure~\ref{fig:device_setup}(b) shows a cross-section of the modulation arm. A SiN waveguide is embedded in a silicon dioxide cladding underneath the TFLN coupon. Unlike slab-loaded arcitectures, the coupon contains a partially etched TFLN rib waveguide, so the optical mode is predominantly confined in the TFLN layer, enabling efficient EO phase modulation. The reference arm contains no TFLN coupon and light propagates only through a passive SiN waveguide. 

Microscope images of the fabricated devices are shown in Fig.~\ref{fig:device_setup}(e). The device used for the cryogenic measurements is highlighted by the enlarged view of the phase-shifter region Fig.~\ref{fig:device_setup}(f). Similar devices that underwent the same fabrication process have been reported to yield insertion losses below 2~dB \cite{zhengMicroTransferPrintingLithium2026}. 
For compatibility with the cryogenic measurement setup, the electrode layout was modified, compared to the previously demonstrated room temperature devices, and a 9~$\mu$m electrode gap was used. To accommodate the RF probe and fiber-array positions in the cryogenic setup, the RF contact pads were located to the side opposite the fiber array, such that the electrodes could be contacted with a ground-signal (GS) probe without obstructing the fiber-array. 
Due to this modified geometry the EO response was investigated under low frequency modulation conditions. 

The cryogenic measurement setup is shown in Fig.~\ref{fig:device_setup}(c,d). The device was mounted inside an attoDRY8000 cryostat and cooled to 4~K. Light from a tunable O-band laser was coupled into the device through a fiber array. A polarization controller was used to optimize excitation of the guided mode. The fiber array and GS probe were aligned using piezoelectric XYZ stages. The transmitted optical power was monitored with a power meter while sinusoidal electrical signals were applied to the modulator using a Source Measurement Unit (SMU).

\section{Cryogenic Electro-Optic Characterization}

Prior to the EO characterization, the transmission spectrum of the MZI was recorded and fitted to determine the quadrature operating point. The laser wavelength was subsequently tuned accordingly to maximize modulation sensitivity.
The EO response was characterized by measuring the transmitted optical power while applying a sinusoidal voltage with frequencies between 10 Hz and 1 kHz. 

The measured temporal traces were fitted using Eq.~\ref{eq:eo_fit}, with the electro-optic coefficient $r_{33}$ treated as a free parameter. The phase offset $\phi_0$ and operating point $\theta$ were additionally included as fitting parameters to account for measurement drift. The corresponding half-wave voltage $V_{\pi}$ was subsequently calculated and tracked as a function of temperature. 
\begin{equation} 
P(t)=\frac{P_{\mathrm{in}}}{2} \left[ 1+\cos\!\left( \Delta\phi\sin(\omega t+\phi_0)+\theta \right) \right] +c, 
\label{eq:eo_fit} 
\end{equation} 
\begin{equation} 
\Delta\phi= \frac{\pi}{\lambda} \frac{n_e^4}{n_{\mathrm{eff}}} \frac{\Gamma L}{g} r_{33}V_a, 
\label{eq:dphi} 
\end{equation} where $\Delta\phi$ is the peak phase modulation induced by the applied voltage. The effective mode index $n_{\mathrm{eff}}$ and optical-electrical overlap factor $\Gamma$ were obtained from Ansys Lumerical MODE simulations. 

\begin{figure*}[h]
\centering
\includegraphics[width=\linewidth]{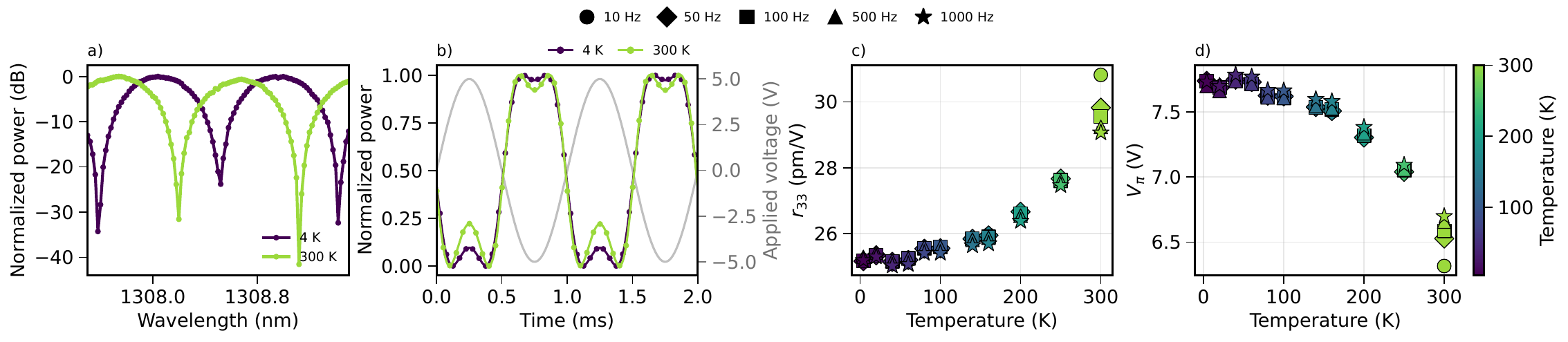}
\caption{Cryogenic electro-optic characterization of the $\mu$TP TFLN device. (a) Measured transmission spectrum at 4~K and 300~K. (b) Representative modulation traces together with the corresponding fits used to extract the electro-optic parameters at 4~K and 300~K. (c) Extracted electro-optic coefficient $r_{33}$ and (d) half-wave voltage $V_{\pi}$ as a function of temperature.}
\label{fig:temp_dep}
\end{figure*}

Figure~\ref{fig:temp_dep} summarizes the cryogenic EO characterization of the $\mu$TP TFLN modulator. Fig.~\ref{fig:temp_dep}(a) shows the normalized transmission spectra measured at 4~K and 300~K. The spectra were normalized to exclude insertion loss variations originating from non-optimized alignment in the cryogenic setup. High extinction ratios of 41.5~dB and 34.3~dB are maintained at 300~K and 4~K, respectively, demonstrating stable optical performance under cryogenic operation. A shift of the interference fringes is observed upon cooldown, attributed to the thermo-optic effect and thermally induced strain from the thermal expansion mismatch. Integrating the temperature-dependent thermo-optic coefficient of TFLN \cite{hanThermoopticCharacterizationThinfilm2025}, $\Delta\lambda = (\lambda_0/n_g)\int_{4\,\mathrm{K}}^{300\,\mathrm{K}} (\mathrm{d}n_\mathrm{eff}/\mathrm{d}T)\,\mathrm{d}T$ with $n_g = 2.1$, yields an expected shift of 5.22~nm, exceeding five FSRs. Continuous spectral tracking during cooldown would be required to resolve the absolute shift. 

Representative modulation traces and corresponding fits are shown in Fig.~\ref{fig:temp_dep}(b). Clear EO modulation is observed at both temperatures, and the agreement between measurement and fit validates the extraction procedure used to determine the EO parameters. The larger modulation depth observed at 300~K compared to 4~K is consistent with the higher Pockels coefficient at room temperature. The extracted electro-optic coefficient $r_{33}$ is shown in Fig.~\ref{fig:temp_dep}(c). The mean value decreases from 29.70~pm/V at room temperature to 25.19~pm/V at 4~K, consistent with the known reduction of the lithium niobate Pockels coefficient at cryogenic temperatures \cite{herzogElectroopticBehaviorLithium2008a}. Correspondingly, the half-wave voltage increases from 6.6~V to 7.7~V (Fig.~\ref{fig:temp_dep}(d)), as expected from the inverse dependence of $V_{\pi}$ on $r_{33}$.

\section{Thermal Cycling Reliability}

\begin{figure}[!h] 
\centering 
\includegraphics[width=0.8\linewidth]{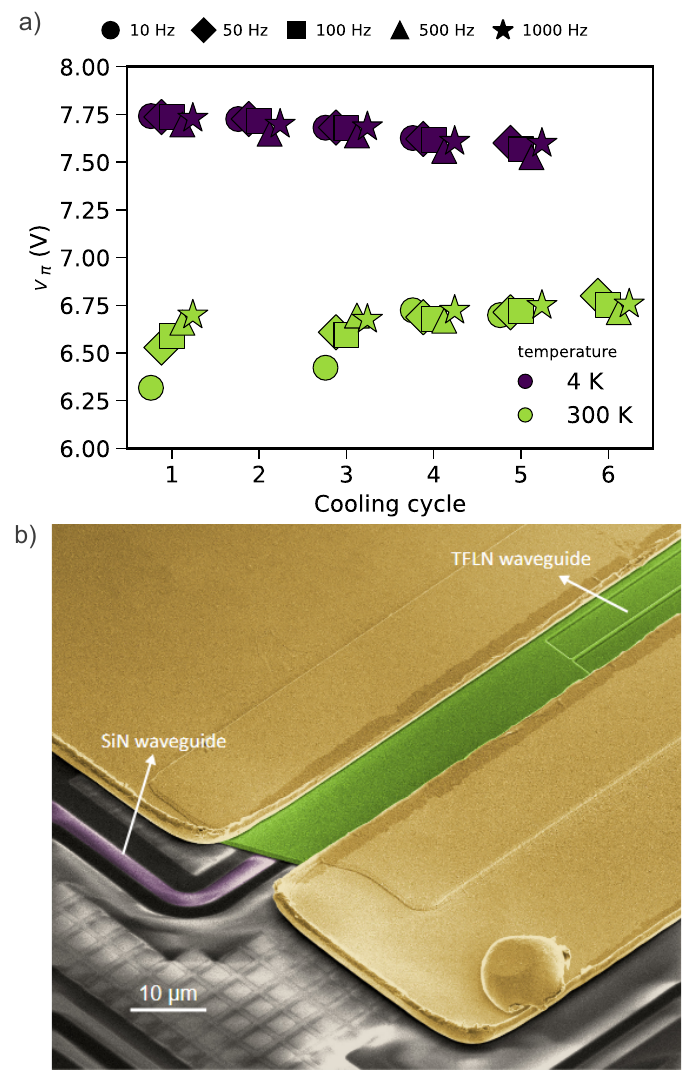}
\caption{Thermal cycling reliability of the $\mu$TP TFLN modulator. (a) Extracted half-wave voltage $V_{\pi}$ measured at 300~K and 4~K during five thermal cycles. (b) SEM of the device after thermal cycling, showing the intact heterogeneous integration stack and $\mu$TP TFLN coupon.}
\label{fig:cycling} 
\end{figure}

To evaluate the reliability of the $\mu$TP device under repeated thermal stress, the modulator was subjected to multiple cooling and warming cycles between room temperature and 4~K. Complete EO characterization was obtained for several of these cycles, and the extracted half-wave voltages are shown in Fig.~\ref{fig:cycling}(a). The extracted $V_{\pi}$ values remained clustered around 6.6~V at room temperature and 7.7~V at 4~K throughout the thermal cycling, with no systematic drift observed. The stability of $V_{\pi}$ under repeated thermal cycling indicates that the $\mu$TP TFLN coupon and its associated interfaces remain mechanically and optically robust under cryogenic operation.

A scanning electron microscope (SEM) image of the modulation section after thermal cycling is shown in Fig.~\ref{fig:cycling}(b). The $\mu$TP TFLN coupon remains well aligned with the underlying SiN waveguide and adjacent metal electrodes, with no visible evidence of delamination or structural damage. Together with the stable $V_{\pi}$ values, these observations demonstrate that the heterogeneous integration remains robust under repeated cycling between room temperature and 4~K.

\section{Conclusion}
We characterized a $\mu$TP TFLN Mach-Zehnder modulator ranging from room temperature down to 4~K. The extracted EO coefficient decreased from a mean value of 29.70~pm/V to 25.19~pm/V, resulting in an increase of the $V_{\pi}$ from 6.6~V to 7.7~V, consistent with the known temperature dependence of TFLN.
Furthermore, no measurable degradation was observed after seven thermal cycles between room temperature and 4~K. These results demonstrate the robustness of $\mu$TP TFLN devices and support their use in cryogenic EO and quantum photonic applications.

\begin{backmatter}
\bmsection{Funding}
This work was supported by the European Research Council (ERC) under the European Union’s Horizon 2020 Research and Innovation Program (ERC grant 101078281 LASIQ and 101042414 Q-AMP) and the Branco Weiss Society. We also acknowledge the support by Fonds Wetenschappelijk Onderzoek (FWO) grant 1S69123N.

\bmsection{Acknowledgment}
We thank Steven Verstuyft, Muhammad Muneeb and Liesbet Van Landschoot from Ghent University-imec for their invaluable aid in fabrication training and advice and Jan de Haan from Ghent University-imec for the SEM inspection.

\bmsection{Disclosures} The authors declare no conflicts of interest.

\bmsection{Data availability} Data underlying the results presented in this paper are not publicly available at this time but may be obtained from the authors upon reasonable request.

\end{backmatter}

\bibliography{LNO}

\bibliographyfullrefs{LNO}

\end{document}